# Asymmetric and Scalable Electronic Hysteresis Induced by Ratchetlike Charge Injections in Van der Waals Heterostructures

## Authors

Linshang Chen[1,2], Rui Mei[1,2], Heng Wu[1,2], Zhengyu Su[1,2], Kenji Watanabe[3], Takashi Taniguchi[4], Lili Wang[1,2], Xuewei Cao[5], Zhongming Wei[1,2,*], Ping-Heng Tan[1,2,*], Kostya S. Novoselov[6] and Yanmeng Shi[1,2,*]

[1] *State Key Laboratory of Semiconductor Physics and Chip Technologies, Institute of Semiconductors, Chinese Academy of Sciences, Beijing 100083, China*

[2] *Center of Materials Science and Optoelectronics Engineering, University of Chinese Academy of Sciences, Beijing 100049, China*

[3] *Research Center for Electronic and Optical Materials, National Institute for Materials Science, 1-1 Namiki, Tsukuba 305-0044, Japan*

[4] *Research Center for Materials Nanoarchitectonics, National Institute for Materials Science, 1-1 Namiki, Tsukuba 305-0044, Japan*

[5] *School of Physics, Nankai University, Tianjin 300071 China*

[6] *Institute for Functional Intelligent Materials, National University of Singapore, Singapore, Singapore*

*Email: zmwei@semi.ac.cn; phtan@semi.ac.cn; ymshi@semi.ac.cn

## Abstract

Anomalous ferroelectric-like electronic hysteresis has recently been reported in intrinsically nonpolar graphene/hexagonal boron nitride (hBN) heterostructures and widely exploited to realize electrically switchable superconductivity, correlated insulators, and neuromorphic functionalities. The origin of this anomalous hysteresis is still under debate, hindering its applications. Among the proposals are moiré-driven charge transfer, twist angles between hBN, conductive sliding ferroelectricity and dielectric defects. Here we study the detailed hysteretic transport properties in dual-gated hBN/graphene/hBN heterostructures. Two devices that share the same moiré and twist angle configurations exhibit strikingly distinct hysteretic responses, allowing us to unambiguously rule out moiré-induced and twist-angle-related mechanisms. Moreover, the ratchet-like charge injections give rise to unconventional hysteresis that is pronouncedly asymmetric and continuously scalable with the sweeping range of external electric fields, in sharp contrast to conventional ferroelectric behavior with fixed coercive fields that is symmetric with respect to zero field. These observations challenge the theoretical scenario in terms of spontaneous interlayer electrical polarizations and lead us to consider the defects within hBN flakes. Our analysis and simulations suggest that the interplay between the defects and conducting channel plays an important role in inducing the ratchet-like charge injections and anomalous hysteresis. Our work provides more insight in the origin of electronic hysteresis in graphene-based van der Waals heterostructures, and the observations of asymmetric and scalable electronic hysteresis could lead to new-generation ultrafast memory and synaptic devices.

# Main text

Van der Waals ferroelectricity, which possesses spontaneous interlayer polarization switchable by external electric fields, has drawn extensive research attention due to its unconventional underlying physic and practical applications in non-volatile memory devices or neuromorphic calculations [1]. Two main mechanisms are responsible for the emergence of the electrical polarization in two dimensional ferroelectric materials: one is the ionic displacement, such as that observed in $CuInP_2S_6$ [2–4], and the other one is the unique interlayer sliding, such as those observed in 3R-$MoS_2$ and twisted transition dichalcogenides [5–13]. Recently, a peculiar electronic ferroelectric-like hysteresis emerges in non-polar graphene/hexagonal boron nitride (hBN) heterostructures [14–29]. Such electronic hysteresis has been utilized to realize electrical switchable superconductivity [22] and Chern insulators [23]. Its non-volatile injection of charge carriers has also enabled the design of synaptic transistors with neuromorphic functionality [24].

In spite of its exciting extensive applications in future electronics, the underlying mechanism remains controversial. Moreover, the observations of both delayed and advanced hysteresis make this type of hysteresis even more dramatic [25]. Dozens of studies have been reported to unveil the microscopic origin, which has been ascribed to interaction-induced charge transfer [14], moiré potential [17,18], conductive sliding ferroelectricity [19] and charge accumulations within dielectric hBN [21]. Several reports also proposed that the twist angle between the top and bottom hBN flakes that encapsulate the middle graphene layer plays an important role in inducing the anomalous hysteresis by forming specific atomic stackings [26,27]. The lack of a complete understanding of its microscopic mechanism hindered its applications and, in particular, the large-scale production that is key for manufacturing large array of devices.

Here in this work, we investigated the anomalous electronic hysteresis in graphene/hBN heterostructures, and reported the asymmetric and scalable hysteresis loops. In two hBN/monolayer graphene (MLG)/hBN devices in which MLG is aligned with two hBN flakes by 0°/30°, although they share the same moiré and twist angle configuration, they exhibit distinct transport behaviours. The emergence of the hysteresis in one device and the absence in the other one strongly suggests that the moiré potential or twist angles at the van der Waals interfaces are not the origin of the anomalous hysteresis. Moreover, we find that the ratchet-like injection of charge carriers gives rise to a very unconventional hysteresis: (I) the center of the hysteresis loop is not fixed at zero external electric fields, and can be at any positions; (II) the size of the hysteresis is not fixed either, and depends on the scanning ranges. In the presence of a spontaneous electrical polarization, a large enough external electric field would maximize the polarization beyond a critical point, and an opposite electric field (coercive field) is needed to flip the polarization, forming a hysteresis loop centered at zero external field, and the size of the loop is fixed depending on the strength of the spontaneous polarization. These unconventional behaviors raise questions on the models based on the spontaneous interlayer electrical polarizations.

We fabricated a hBN/MLG/hBN heterostructure by aligning the straight edges of graphene and hBN flakes, and the device optical image is shown in Fig. 1a. The schematic of alignment is shown in Fig. 1b, in which MLG is aligned to both top and bottom hBN flakes. The second harmonic generation (SHG) measurement indicates that the two hBN flakes are orientated by 30° (Fig. 1c). Two devices, D1 and D2 with metal top gate and graphite back gate, are made from the same heterostructure stack, meaning that the two devices have the same moiré superlattice and twist angle configuration. Indeed, the four-terminal longitudinal resistance as a function of top gate voltage $R_{xx}$ ($V_{tg}$), shown in Fig. 1d, exhibits typical transport behavior of aligned MLG devices. Their resistance peaks, corresponding to the charge neutral point (CNP), hole full-filling and electron full-filling states, emerge. The SHG and transport measurements prove that MLG in D1 and D2 are aligned with two hBN flakes by 0° and 30°, respectively. Strikingly, however, these two devices present distinct hysteretic responses. No hysteresis is observed in D1, while a huge hysteresis is present in D2. To directly compare the transport properties of the two devices, we replot $R_{xx}$ as a function of relative top gate voltage $\Delta V_{tg} = V_{tg} - V_{tg}^{CNP}$ by subtracting $V_{tg}^{CNP}$ where CNP appears, shown in Fig. 1e. The perfect alignment of the three resistance peaks clearly indicates that D1 and D2 share exactly the same twist angle configuration and moiré superlattice wavelength.

To further confirm the moiré superlattice, we examined the transport data of device D1, which has no hysteresis. Fig. 1f displays the symmetrized four-terminal resistance $R_{xx}$ and anti-symmetrized Hall resistance $R_{xy}$ as a function of carrier density in finite perpendicular magnetic fields $|\mathrm{B}| = 0.5\mathrm{T}$ (or resistance versus $n$-$D$ in Supplementary Figure S1a-b in Supplementary Materials (SM) [30]). In addition to the three resistance peaks at CNP and full fillings of $1^{st}$ conduction and valence bands, additional pronounced resistance peaks also emerge, that are attributed to van Hove singularities (vHS). The fully filled states on the hole side—specifically at $4n/n_s = 0, -4, -8$ — are clearly resolved (see also Supplementary Figure S1c–d). By further extracting $n_s = 4/\mathrm{A} = 8/\sqrt{3}\lambda^2 \approx \pm 2.22 \times 10^{12}\ \mathrm{cm}^{-2}$, the corresponding superlattice constant $\lambda \approx 14.4$ nm, indicating that MLG is well-aligned with one hBN flake. A similar moiré wavelength of 14.2 nm, shown in Fig. 1g, is also determined from the period of Brown-Zak oscillations (See Fig. 1g and SM Section 1 [30]).

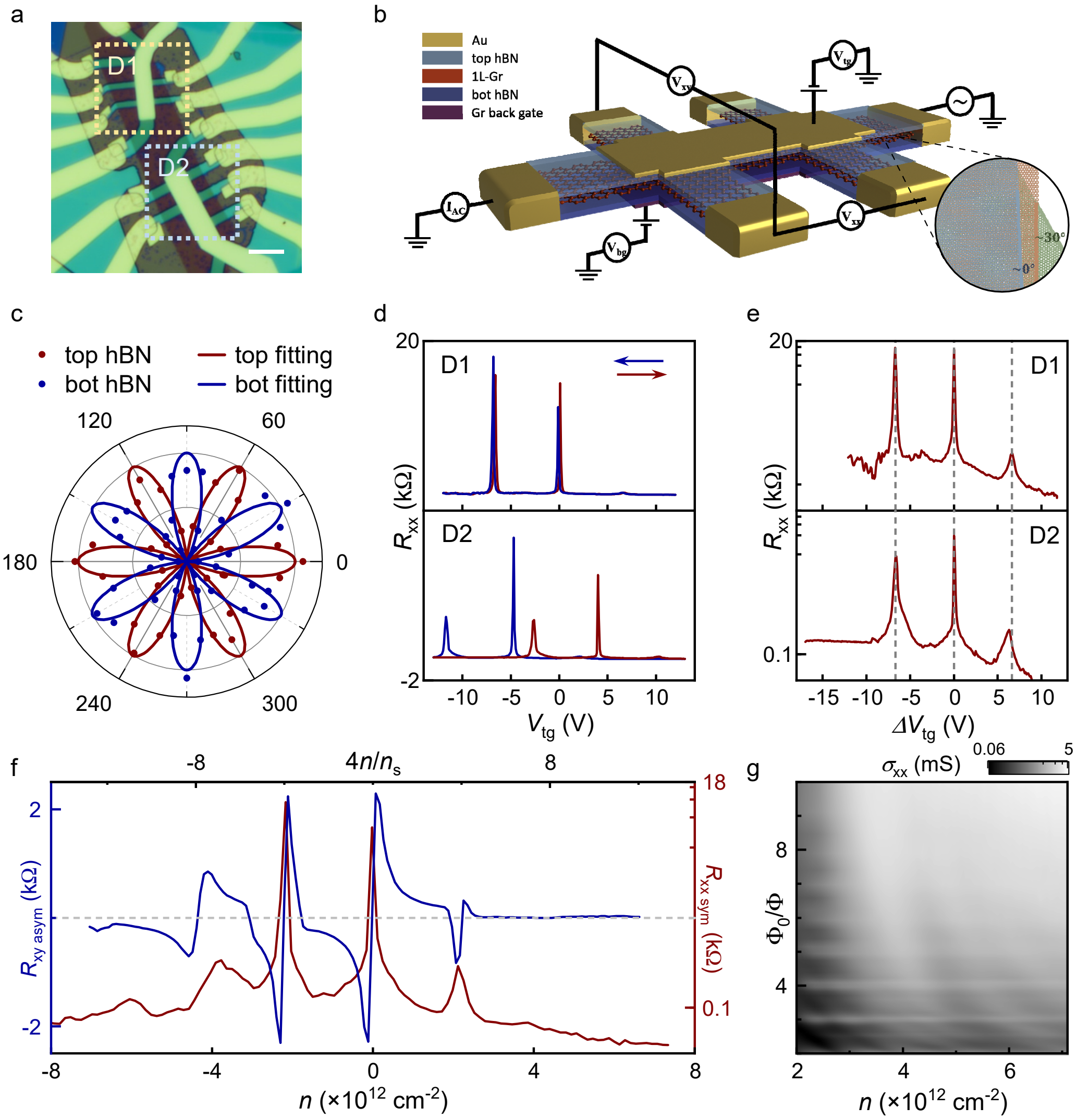

**Fig. 1 The moiré and hysteresis of aligned MLG device D1 and D2.** **a,** Optic capture of Hall-Bar device D1 and D2 fabricated from the same aligned MLG stack. The scale bar is 2μm. **b,** Schematic of dual-gate device and measurement setup with gold top gate and graphite back gate. The inset shows well-aligned 0/30° moiré pattern of the devices. **c,** The SHG measurement of top- and bottom-hBN. The data is plotted in coordinates system of top hBN. **d,** Four-terminal longitude resistance $R_{xx}$ of D1 (top) and D2 (bottom), as a function of top gate voltage $V_{tg}$ in two opposite sweeping directions, and a giant hysteresis in D2 emerges. **e,** Logarithmically plotted $R_{xx}$ as a function of relative top gate voltage $\Delta V_{tg} = V_{tg} - V_{tg}^{CNP}$, demonstrating that the two devices share identical twist angle configuration and moiré superlattice wavelength. **f,** Symmetrized longitude resistance $R_{xx}$ and anti-symmetrized Hall resistance $R_{xy}$ as function of charge carrier density $n$ (bottom axis) and the normalized filling factor $4n/n_s$ (top axis). Integer values $4n/n_s=4N$ indicate full filling of the N-th moiré miniband. **g,** Brown-Zak quantum oscillation $\sigma_{xx}$ ($n$, $\Phi_0/\Phi$) of D1, where $\Phi = BA$ is the magnetic flux through a moiré unit cell and $\Phi_0=h/e$, where $h$ is the Planck constant and $e$ is electron charge, respectively.

We next study the anomalous hysteretic behaviors in device D2 in detail. Fig. 2a plots $R_{xx}$ as a function of the external electric fields $V_{tg(bg)}/d_{tg(bg)}$ induced by $V_{tg(bg)}$, where $d_{tg(bg)}$ is the thickness of top (bottom) hBN flake. $R_{xx}(V_{bg}/d_{bg})$ exhibits normal transport behavior, where forward and backward scans of $V_{bg}$ show negligible hysteresis. On the contrary, however, $R_{xx}(V_{tg}/d_{tg})$ presents a pronounced hysteresis, which is in a delayed fashion, between forward and backward scans of $V_{tg}$. Fig. 2b-d plot the dual-gate mappings $R_{xx}(V_{tg}, V_{bg})$ acquired by fast-scanning $V_{tg}$ and slowly-stepping $V_{bg}$. Similar to previous reports, two distinct regions can be clearly defined. One is the normal region, where the resistance peak ridges run along the diagonal line, and the other is the screened region, where the resistance peak ridges run parallel to $V_{tg}$ axis. The size of hysteresis regions is barely dependent on $V_{bg}$, confirming that the hysteresis is only related to the top part of the device.

To quantitatively characterize the hysteresis, we measured the Hall effect and extracted the carrier density for both forward and back scans of $V_{tg}$, shown in Fig. 2e. Apparently, in the screened region, the carrier density is a constant, implying that no charge accumulates in the MLG channel although $V_{tg}$ is being swept. In the normal region, the carrier density is normally tuned by $V_{tg}$, and it changes signs at CNP and full-filled states. Detailed analysis reveals that the hysteresis emerges when the scanning direction of $V_{tg}$ is reversed, no matter at what voltage magnitude. This ratchet-like behavior gives rise to surprising observations. As shown in Fig. 2f, when the sweeping range of top gate is smaller than 8 V, the system remains stuck in the screened state throughout the measurement. What’s more striking is that this behavior depends only on the sweeping range, not on the magnitudes of $V_{tg}$. Fig. 2f plots three different $R_{xx}(V_{tg}, V_{bg})$ measurements, in which $V_{tg}$ are swept between (-10 V, -7 V), (-4 V, +4 V), and (+7 V, +10 V), respectively. Although the absolute magnitudes of $V_{tg}$ are different, their sweeping ranges are all $\leqslant$ 8V. This observation suggests that as long as the sweeping range is smaller than some limit, the stuck-in-screened behavior emerges.

We also noticed that, when $V_{tg}$ sweeping direction is reversed, the graphene channel does not enter screening region immediately, but seems keep being tuned along the trend of previous sweeping (SM Section 3 and Supplementary Figure S4 [30]), suggesting sluggish carrier dynamics or slow charge redistribution in system.

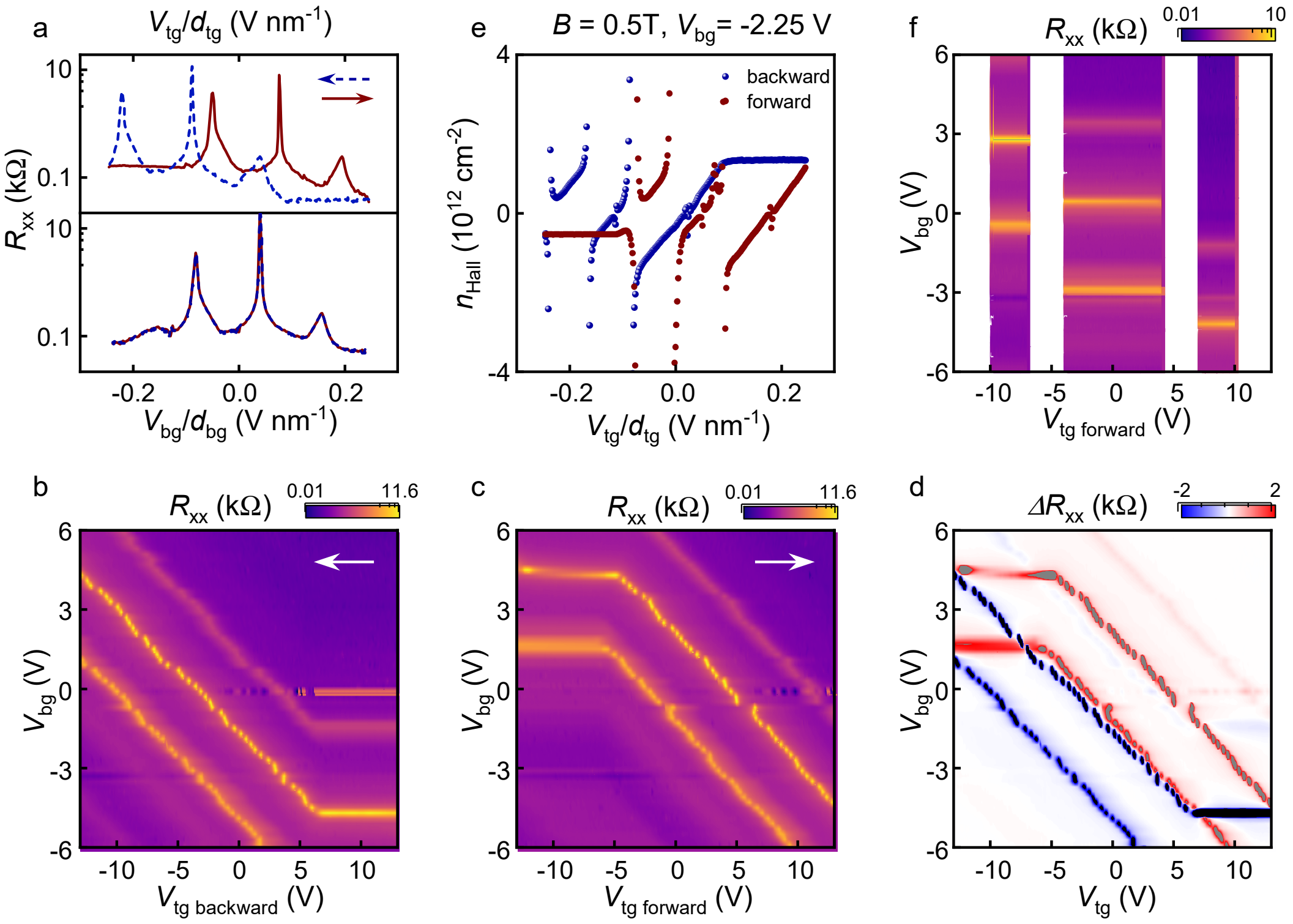

**Fig. 2 Delayed hysteresis and anomalous screening of $V_{tg}$ in device D2.** **a,** Longitude resistance $R_{xx}$ as function of external electric fields $V_{tg}/d_{tg}$ (top) and $V_{bg}/d_{tg}$ (bottom), where $d$'s are the thickness of encapsulating hBN flakes. Delayed hysteresis emerges only when sweeping top gate back and forth. **b-c,** Longitude resistance $R_{xx}$ tuned by dual-gates, where $V_{tg}$ is fast backward (**b**) and forward (**c**). **d,** Resistance difference $\Delta R_{xx}$ defined as $R_{xx}^{forward}$-$R_{xx}^{backward}$ from (b-c). **e,** Hall carrier density $n_{Hall}$ as function of $V_{tg}$, extracted from anti-symmetrized Hall resistance $R_{xy}$ under B = ±0.5 T and $V_{bg}$ = -2.25V. In the screening regime, the Hall carrier density remains nearly constant, whereas in the normal regime it exhibits a linear dependence, yielding a top gate capacitance of $C_{tg} = 5.6 \times 10^{-4}$ F·m$^{-2}$. Red (blue) color denotes forward (backward) sweeping directions in measurement. **f,** The system is trapped in screened state within small $V_{tg}$ sweeping range ($\Delta V_{tg} \leqslant 8$V) at negative, zero-symmetric, and positive $V_{tg}$ sides, respectively.

The appearance of secondary Dirac points in D2 makes the analysis of hysteresis in terms of carrier density complicated. Therefore, we now show the hysteretic behaviors in another device T1, which is a tetralayer graphene encapsulated between hBN flakes. This device exhibits similar hysteretic behaviors. Top gate is also screened when reversing its sweeping direction in T1, while back gate serves as the normal gate (Fig. 3a). Supplementary Figure S5a plot $R_{xx}(V_{tg}, V_{bg})$ for the forward and backward sweep of $V_{tg}$.

The anomalous screening also leads to another unexpected and unconventional phenomena, asymmetric hysteresis. Shown in Fig. 3b-c, we only scan $V_{tg}$ on the negative (left) and positive (right) side. It turns out that the hysteresis loops are reduced, and appear only on the negative and positive $V_{tg}$ side accordingly. When the sweep range is $\leqslant$ 5V, shown in Fig. 3d, the device is stuck in the screened state similar to D2. This observation indicates that the unconventional hysteresis loop is not necessarily symmetric with zero external electric fields, and can be asymmetric instead depending on the sweeping range. Fig. 3e plots the Hall carrier density as a function of $V_{tg}$ with three different sweeping ranges. When $V_{tg}$ is swept between (-6 V, +6 V), the hysteresis loop of $n_{Hall}$ is symmetric with respect to zero voltage (orange symbols in Fig. 3e). However, when $V_{tg}$ is swept between (0 V, +10 V), a complete hysteresis loop can also be formed on positive $V_{tg}$ side only (violet symbols in Fig. 3e). Similar phenomenon is observed when is the $V_{tg}$ sweeping range is on the negative $V_{tg}$ side (green symbols in Fig. 3e).

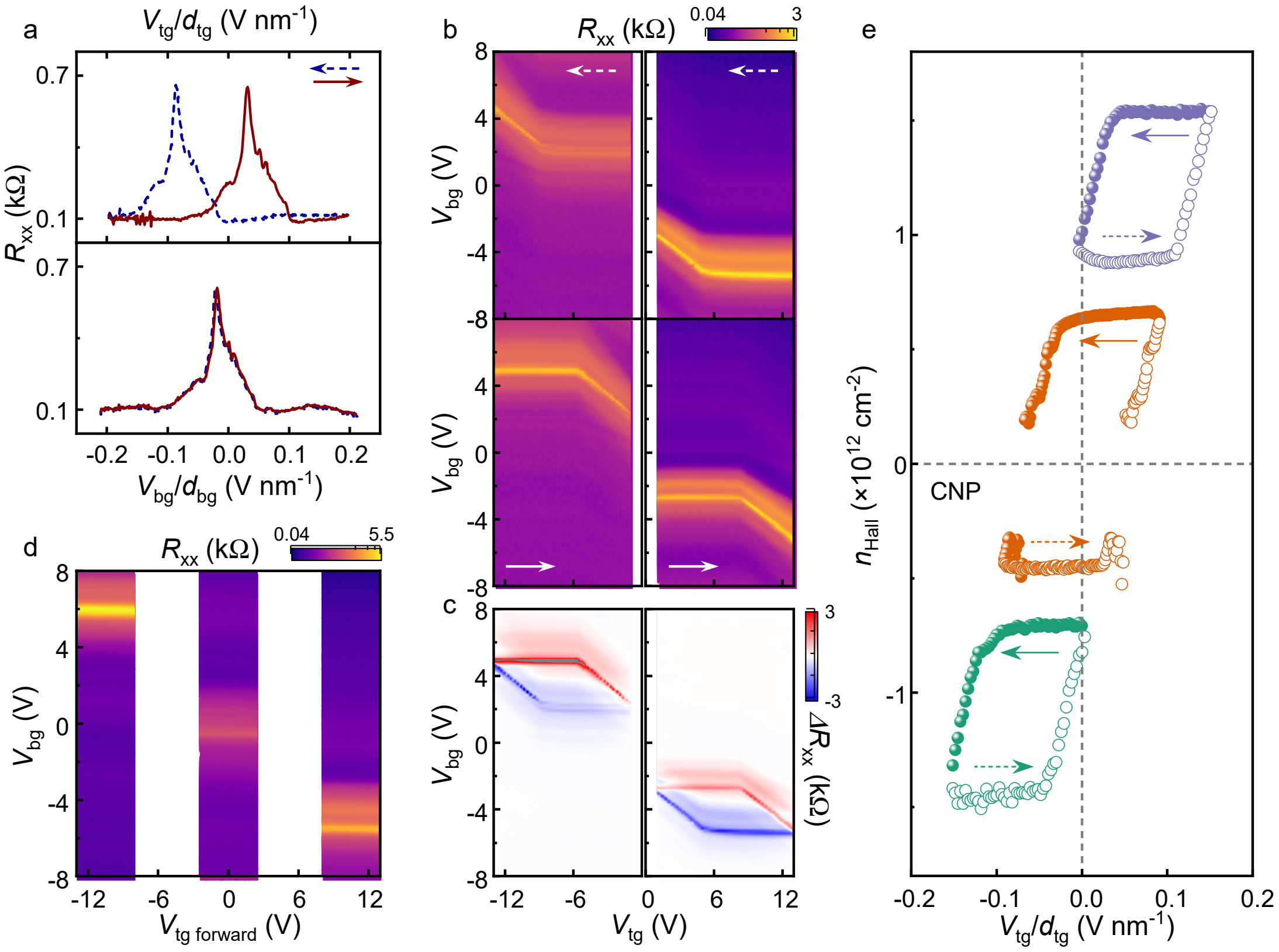

**Fig. 3 Asymmetric hysteresis loops in T1. a,** Longitude resistance $R_{xx}$ as function of external electric fields $V_{tg}/d_{tg}$ (top) and $V_{bg}/d_{tg}$ (bottom), where $d$'s are the thickness of encapsulating hBN flakes. Similarly, delayed hysteresis emerges only when sweeping top gate back and forth, and back gate exhibits normal behavior. **b,** Longitude resistance $R_{xx}$ tuned by dual-gates, where $V_{tg}$ serves as the fast axis and swept only on negative (left) (-13 V, -1 V) and positive (right) (+1 V, +13 V) side. The top and bottom sub-plots represent different sweeping directions respectively. **c,** $\Delta R_{xx} \equiv R_{xx}^{forward} - R_{xx}^{backward}$ calculated from (b). **d,** The system is totally stuck in screened state within small $V_{tg}$ sweeping range ($\Delta V_{tg}$ = 5 V) at negative, zero-symmetric and positive sides respectively. **e,** Asymmetric hysteresis loops of Hall carrier density $n_{Hall}$ formed within different regions of top gate $V_{tg}$ = (-10 V, 0 V) (green, bottom left), (-6 V, +6 V) (orange, middle), and (0 V, +10V) (violet, top right). The measurements in (e) are obtained under a perpendicular magnetic field $B$ = +1 T.

Fig. 4a-b plot the ratchet-like charge injections. In Fig. 4a, when lowering $V_{tg}$ from 8V to 1.2V, $n_{Hall}$ first remains constant (screened), then starts decreasing, indicating injection of holes to the MLG channel. However, in the reverse scan from 1.2V to 5.8V, $n_{Hall}$ remains unchanged again, suggesting that holes are not reversibly removed from MLG channel by raising $V_{tg}$. Overall, lowering $V_{tg}$ along the blue lines injects holes to graphene channel, while reversing scanning directions at any position along the blue lines in Fig. 4a leaves the system entering screening state. Similarly, ratchet-like electron injection is plotted in Fig. 4b. Altogether, the observations in Fig. 4a and b are analogous to the backlash effect in mechanical systems (see Supplementary Section 5). This asymmetric ratchet-like charge injections lead to another unconventional aspect of the hysteresis, that the hysteresis loops are scalable. Fig. 4c plots $n_{\text{Hall}}$ ($V_{\text{tg}}$) with three different sweeping ranges of +/-6V(violet), +/-8V(orange) and +/-10V(green), respectively. With increasing sweeping range, the area of the hysteresis loop increases accordingly, leading to a continuously scalable ferroelectric-like response. Additional measurements show that this scalable hysteresis is insensitive to the sweep rate spanning over two orders of magnitude and remains robust for multiple scanning cycles (SM Section 8 and Supplementary Figure S8 [30]).

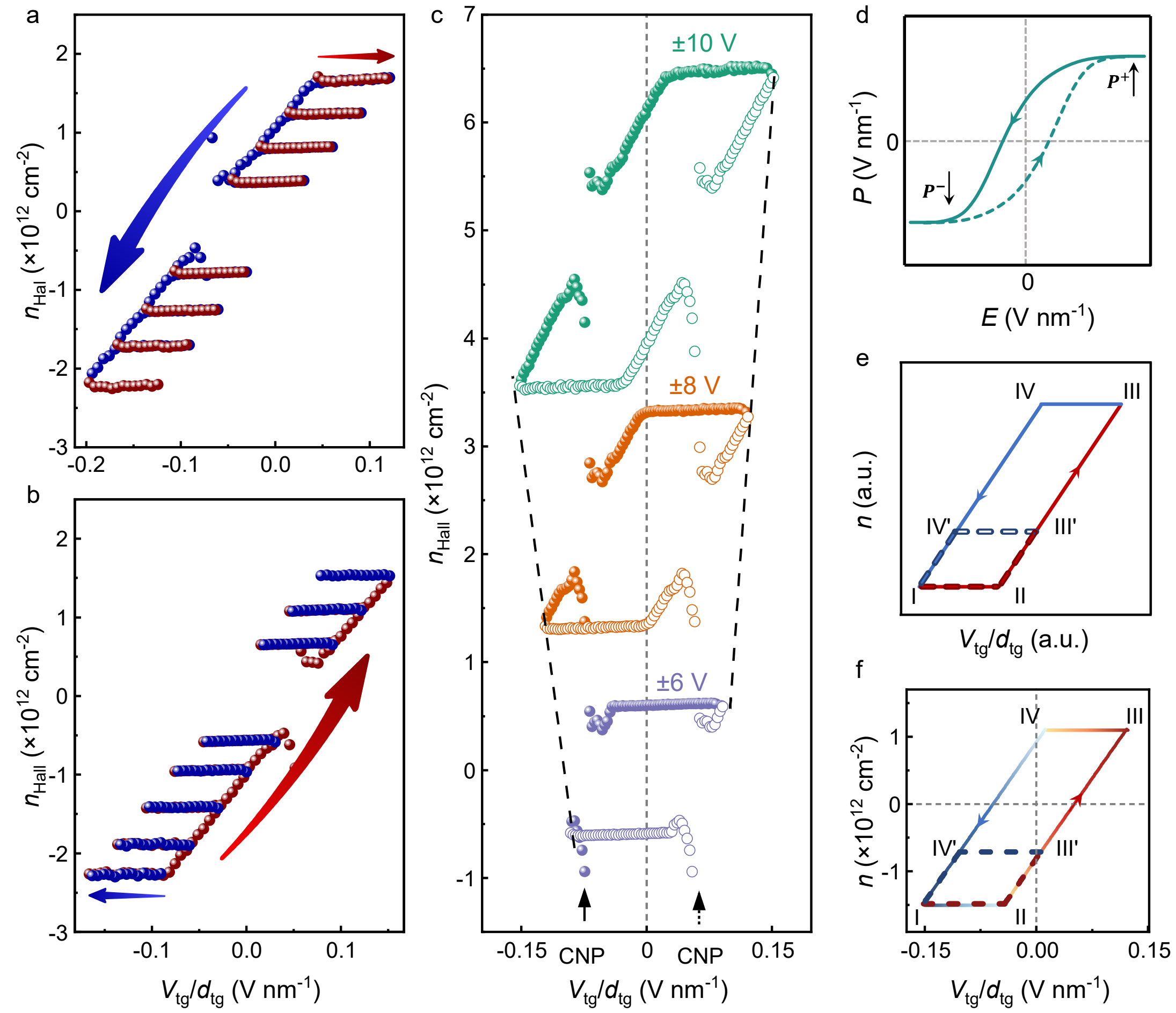

**Fig. 4 Continuously scalable hysteresis loops. a-b,** Ratchet-like charge injections of $n_{\text{Hall}}$ ($V_{\text{tg}}$) for holes(a) and electrons(b) measured at perpendicular magnetic field B = 1T. **c**, Scalable hysteresis loops obtained within different sweeping ranges of +/-6V(violet), +/-8V(orange) and +/-10V(green), respectively. Hysteresis loops can be formed provided sweeping range is larger than screening width. The data are shifted vertically for clarity. **d,** Representative hysteresis loop in conventional ferroelectric systems as a function of the electric field $E$. $P^+$ and $P^-$ indicate the maximized polarizations under large electric fields. **e,** Schematic of the anomalous hysteresis we observed, of which the hysteresis loop is scalable and asymmetric with respect to zero field. **f,** Simulated carrier density $n$ as function of gate $V_{\text{tg}}$ within asymmetric sweeping range (-10 V, +8 V) shown by solid line, and sweeping range (-10 V, +0.4 V) displayed with dashed line. The initial density is assumed as $n^{\text{I}}$ = -1.48 ×$10^{12}$ $cm^{-2}$. Detailed calculation process can be found in SM Section 7 [30].

Altogether, the distinct hysteretic transport behaviors between D1 and D2 enable us to conclude that electronic correlations, moiré potential, twist angles at interfaces are insignificant factors in inducing the anomalous hysteresis. Moreover, the asymmetric and scalable hysteresis is out of expectations and poses challenges on the explanations in the framework of existing spontaneous electrical polarization, suggesting that the electrical polarization, including the lattice-driven and sliding ferroelectricity, could also be ruled out. In the presence of an electrical polarization, a large enough electric field would saturate the polarization, which can be flipped by an opposite coercive field and maximize in the opposite direction eventually. Sweeping up and down of external fields leads to the formation of a hysteresis loop, that is approximately symmetric with respect to zero external electric field (Fig. 4d). Although in some circumstances, such as in the presence of disorders, this loop could be slightly asymmetric [36], this effect is very minor. The scalability of the hysteresis loops makes the model based on electrical polarization even more unlikely, as the continuously scalable hysteresis means that the spontaneous polarization magnitudes vary with external electric fields. Since the lattice-driven ferroelectricity is ruled out, it strongly suggests that the anomalous hysteresis we observed has an electronic origin. Although charge-driven electronic polarizations could, in principle, scale with external electric fields [17], the asymmetric hysteresis could not be inferred from electronic ferroelectricity. Thus, our observations call for a new theoretical scenario beyond spontaneous electrical polarization for its understanding.

We believe that the ratchet-like injection of charge carriers in the graphene channel is key to produce the asymmetric and scalable electronic hysteresis loops. The aforementioned experimental observations and discussions lead us to consider the effect of defects induced charge distributions in the dielectric hBN flake, as proposed in a recent work [21]. Indeed, charge emissions from defects in hBN could give rise to persistent and reversible electrostatic doping in graphene/hBN heterostructures [37]. Charge carrier trapping and releasing in hBN defects have also been reported to resulting hysteresis [38]. We emphasize here that the electronic hysteresis reported in our work is different from that arising from surface impurities. At present, our observation and analysis suggest that electrically active defect states within hBN are the likely origin of the anomalous hysteresis, although our transport measurements do not identify the specific microscopic species involved. Determining their microscopic origin will require further local structural or spectroscopic characterization such as Raman spectroscopy analysis and transmission electron microscopy analysis. Carbon and oxygen impurities have been demonstrated experimentally using photoluminescence and scanning tunneling microscopy [39–42]. The charges that accumulate within hBN could be emitted out by Poole-Frenkel mechanism [21,37,43], which proposed that an electric field enables the emission of charges from defect traps, or mobile charges contributed by donor and acceptor defects. Recently, a few works attempt to identify the defect type within hBN [19,21,44]. In particular, hBN edges and line defects were reported to be associated with similar anomalous hysteresis in non-moiré graphene/hBN devices, although the microscopic nature and the underlying mechanism are still not clearly identified [44]. Regardless of the nature of the defects, after the trapped charges escape the defect potential, the charges move within hBN layers and accumulate in the presence of gate electric field.

In the Supplementary Materials Section 6, we proposed two possible scenarios that could explain the ratcheting charge injections by incorporating an internal electric field that has a saturated value. Fig. 4e depicts a typical hysteresis loop schematic tracing points I-II-III-IV and back to point I. In short, along I-II, this is the process when the charges accumulate, leading to the screening state, and the internal electric field $E$ is being built up until it reaches $E = E_C$. Along II-III is a dynamic process, where the defect charges and carriers in graphene channel change simultaneously to maintain saturated $E_C$. When $V_{tg}$ is swept in the opposite direction at point III, defect charges change while $n_{Hall}$ remain constant, until it reaches at point IV when $E = -E_C$. Similarly, process IV-I is also a dynamic process to maintain $E = -E_C$. At point I, the sweeping direction of $V_{tg}$ is reversed again, and $E$ changes from $-E_C$ to $E_C$ along I-II. However, when $V_{tg}$ is reversely scanned at III’ instead, a smaller hysteresis loop is formed. Within this intuitive phenomenological model, we are able to simulate the dependence of $n_{Hall}$-$V_{tg}$, shown in Fig. 4f. The details of the simple model and simulation can be found in SM Section 7 [30].

In summary, our observation in the distinct hysteretic transport behaviors in D1 and D2, that share the same moiré superlattice and interface twist angles, provides compelling evidence that moiré potential or the twist angles are not important factors that induce the anomalous hysteresis. We note that sliding ferroelectricity associated with local stacking faults or domain walls within hBN may also contribute to the hysteresis in graphene channel. Indeed, graphene devices coupled to sliding-ferroelectric materials, such as rhombohedral-stacked TMD [12] and parallel-stacked bilayer hBN [11,13], have exhibited hysteretic transport arising from switchable interfacial polarization. However, such polarization switching generally involves characteristic saturation polarizations and switching-field scales. The pronounced asymmetry, continuous scalability, and ratchet-like screening observed here are difficult to explain solely through conventional ferroelectric switching, and instead favor a mechanism dominated by defect-mediated charge injection and redistribution. The asymmetric and scalable hysteresis challenges the theoretical explanations in terms of spontaneous electrical polarization, including lattice-driven, interlayer-sliding-driven and electronic ferroelectricity. Our analysis reveals that the ratchet-like charge injection in the conductive channel is key in understanding our experimental observations, and that the interplay between defects and conductive channel plays an important role here. Although the phenomenological model we present can reproduce the ratchet-like charge injection as well as the asymmetric and scalable hysteresis, the microscopic type of the responsible defects remains unsolved. A recent related work associated similar hysteresis with hBN edges and line defects [44], providing complementary support for a defect-assisted picture. Further systematic studies are required to clarify the sufficient conditions for producing this unconventional scalable hysteresis. Once the type of defects is identified, intentional defect engineering could lead to new design of devices that are useful for memory and neuromorphic calculations.

*Note – During the preparation of our manuscript, we became aware of a related work on the defect-induced anomalous hysteresis in graphene/hBN heterostructures* [44]

## Data availability

All relevant data are available from the corresponding author on reasonable request.

## Acknowledgements

This work was sponsored by the National Key Research and Development Program of China (Grant No. 2024YFA1409700), the National Natural Science Foundation of China (Grant No. 12274402, 62125404, U24A20285), Beijing Natural Science Foundation (Grant No. Z220005), the Science Foundation of the Chinese Academy of Sciences (Grant No. JCPYJJ-22012). K.W. and T.T. acknowledge support from the JSPS KAKENHI (Grant Numbers 21H05233 and 23H02052) and World Premier International Research Center Initiative (WPI), MEXT, Japan.

## Competing interests

The authors declare no competing interests.